\documentclass[sigplan,nonacm]{acmart}

\newcommand{\fm}[1]{\textcolor{magenta}{[fm: #1]}}
\newcommand{\xmi}[1]{\textcolor{green!60!black}{[xmi: #1]}}
\begin{document}

\title{Neural Calibration of Priors for Circuit-Level Quantum LDPC Decoding}

\author{Xiangjun Mi}
\email{xmi@ncsu.edu}
\affiliation{%
  \department{Department of Computer Science}
  \institution{North Carolina State University}
  \city{Raleigh}
  \state{North Carolina}
  \country{USA}
}

\author{Huiyang Zhou}
\email{hzhou@ncsu.edu}
\affiliation{%
  \department{Department of Electrical and Computer Engineering}
  \institution{North Carolina State University}
  \city{Raleigh}
  \state{North Carolina}
  \country{USA}
}

\author{Frank Mueller}
\email{fmuelle@ncsu.edu}
\affiliation{%
  \department{Department of Computer Science}
  \institution{North Carolina State University}
  \city{Raleigh}
  \state{North Carolina}
  \country{USA}
}

\begin{abstract}
  Fault-tolerant quantum computing over logical qubits provides a path
  to running large quantum circuits but requires state encoding in
  logical qubits coupled with accurate and fast quantum error
  correction.  We propose a syndrome-conditioned framework for the
  calibration of priors used in the decoding of error syndromes for
  quantum low-density parity-check (qLDPC) codes to increase both
  accuracy and speed. The method exploits a spacetime graph neural
  network (GNN) to adjust circuit error-mechanism probabilities on a
  per-shot basis. The framework may also extend to non-Clifford
  syndrome-extraction circuits admitting compatible spacetime
  representations. For three representative bivariate bicycle (BB)
  codes, including the Gross code, we train a 30-block GNN at one
  physical error rate and evaluate it without retraining across seven
  different error rates. Using identical decoding shots, GNN
  calibration of priors reduces the logical error rate (LER) per round
  for belief propagation (BP) in all combinations of code--rate
  settings, with a mean relative reduction of $71.7\%$. For BP with
  ordered-statistics decoding (BP-OSD), calibration achieves a mean
  reduction of $48.8\%$ across all settings with nonzero baseline LER. Both
  variants record zero logical failures over one million shots in the
  remaining setting. Accounting for the generation and delivery of
  priors, calibration reduces mean end-to-end latency in 19 of 21 settings for
  each decoder, yielding geometric mean speedups of $3.10\times$ for
  BP and $3.68\times$ for BP-OSD. Notably, calibrated BP outperforms
  original-prior BP-OSD in both accuracy and latency in 10 of 21
  settings. Under a decoding deadline of 20\,ms, calibration also increases
the fraction of shots decoded correctly from $42.84\%$ to $98.29\%$
for Relay-BP and from $0.96\%$ to $99.70\%$ for Tesseract. These results demonstrate that the calibration of priors improves
BP decoding accuracy and efficiency, reduces reliance on OSD
post-processing, and enhances decoding performance under
stringent time constraints.
\end{abstract}

\keywords{Quantum error correction, qLDPC codes, quantum memory decoding, graph neural networks, calibration of priors}

\maketitle
\section{Introduction}
\label{sec:introduction}


Quantum error correction (QEC) protects quantum information by encoding
logical qubits into larger physical systems and extracting error syndromes
without directly measuring the encoded information. Practical fault-tolerant
quantum computing requires both low hardware overhead and accurate,
efficient classical decoding. Quantum low-density parity-check (qLDPC)
codes offer a promising approach through sparse stabilizer checks and
high encoding rates~\cite{breuckmann2021qldpc}. Among them, bivariate
bicycle (BB) codes combine low-weight stabilizer checks with multiple
logical qubits per code block, making them attractive candidates for
low-overhead quantum memories~\cite{bravyi2024high,berthusen2025local,xiao2026insitu}.
Among them, the $[[72,12,6]]$, $[[144,12,12]]$ (Gross), and
$[[288,12,18]]$ (double Gross) codes are popular, which we shall
denote as BB72, BB144, and BB288, respectively, while retaining their
full $[[n,k,d]]$ parameters in figures and tables.

For qLDPC codes, belief propagation (BP) exploits sparse parity-check
structures to iteratively update beliefs about individual
faults~\cite{poulin2008iterative}. Its decoding accuracy can be
improved by employing ordered-statistics decoding (OSD) when BP fails,
yielding BP-OSD, an effective decoder for circuit-level BB
codes~\cite{roffe2020decoding,bravyi2024high}.
Relay-BP introduces memory-dependent updates to mitigate BP
oscillations~\cite{muller2025relay}.
Search-based alternatives explore candidate error patterns through
A* search in Tesseract~\cite{beni2025tesseract} and beam
search~\cite{ye2026beam}.
FusionQ addresses decoding latency by decomposing the decoding problem
into local tasks and combining their solutions into a global
correction~\cite{zhou2026fusionq}.
Machine learning has also emerged as a promising approach to decoding
surface and qLDPC codes~\cite{chamberland2026predecoder,mi2026uncertainty,
gu2026scalable,liu2025diffusion,blue2026machine,yan2026foundation}.

While these approaches improve decoding through modified update rules,
post-processing, search strategies, or learned inference, we investigate a complementary approach, specifically by \emph{calibrating the priors supplied to existing decoders}.
%
%
Priors represent the probabilities of individual error mechanisms
occurring before observing the detector record.
For circuit-level decoding, these probabilities are typically
obtained from detector error models (DEM) constructed by propagating
faults specified by a physical noise model through the syndrome
extraction circuit.
As such, we focus on BP and BP-OSD, because they are widely used for qLDPC decoding and provide
representative approaches with and without fallback post-processing,
and investigate whether syndrome-conditioned calibration of priors
can simultaneously improve decoding accuracy and reduce latency
without modifying their underlying decoding algorithms.

Previous studies have demonstrated the importance of estimating accurate
fault probabilities from syndrome statistics.
Chen et al.\ estimated correlated-error probabilities for a matching
decoder in a $[[4,1,2]]$ hardware experiment~\cite{chen2022calibrated}.
Wagner et al.\ established conditions under which syndrome statistics
identify the logical channel induced by Pauli noise~\cite{wagner2023logical}.
Sivak et al.\ optimized decoder priors directly against logical decoding
performance in repetition- and surface-code
experiments~\cite{sivak2024optimization}.
Takou and Brown estimated fault probabilities on decoding hypergraphs
by accounting for overlapping detector signatures~\cite{takou2025estimating},
with subsequent validation on surface-code hardware~\cite{takou2026logical}.
However, extending these estimators to circuit-level BB codes
remains challenging due to larger, overlapping detector supports
and the need to preserve the correspondence between estimated
fault probabilities and logical effects~\cite{derks2025designing,
  takou2025estimating,takou2026logical}. More recently,
Xiao et al.\ developed a framework for estimating
the parameters of local Pauli channels and logical error rates
from syndrome statistics, with applications to gate calibration
and logical circuit benchmarking~\cite{xiao2026insitu}.

Estimation of priors is also important under time-varying physical noise.
Nayak et al.\ used syndrome measurements to adapt decoder priors under
radiation-induced correlated noise~\cite{nayak2026iterative}.
Windowed syndrome statistics enable the tracking of changing fault
probabilities~\cite{bhardwaj2026adaptive}, while recent detector
firing rates can inform logical-qubit relocation and hardware
recalibration~\cite{poster2026reloqate}.

In contrast to previous studies on noise characterization and decoder
optimization of priors using data collected across multiple shots, we
investigate shot-specific calibration of DEM priors conditioned on individual detector records.
Following the sampling convention of the popular QEC simulator
Stim~\cite{gidney2021stim}, a \emph{shot} denotes a complete execution
of a memory circuit, including all syndrome extraction rounds and the
final data qubit readout. For a given QEC circuit and noise model, all
shots share the same original DEM priors, but their detector records
generally differ due to stochastic fault occurrences. Moreover,
circuit-level faults can propagate through the syndrome extraction
circuit and produce overlapping detector signatures across space and
time, complicating the inference of underlying error patterns.
Nevertheless, each detector record provides evidence about the
relative likelihood of individual error mechanisms, motivating the
calibration of DEM priors for each shot.

We exploit this evidence using a spacetime graph neural network (GNN)
that {\em calibrates the original DEM priors} conditioned on the detector
record of each shot. The calibrated priors are subsequently supplied
to standard BP and BP-OSD and remain fixed throughout decoding.
To evaluate generalization across physical error rates, we train one
network per code at a single physical error rate and apply it, without
retraining, to the corresponding DEM priors at different test rates
under the same circuit-level noise model.

Our main contributions are as follows:\\
\noindent\textbf{Syndrome-conditioned calibration of priors.}
We develop a spacetime GNN that jointly processes detector records
and original DEM priors to produce shot-specific calibrated
probabilities for individual circuit error mechanisms.
The learned calibrator generalizes across physical error rates
without modifying the underlying decoding algorithms or
requiring retraining.

\noindent\textbf{Improved decoding accuracy and BP convergence.}
We evaluate the effects of calibrating priors on logical error
rate (LER), BP convergence, and OSD invocation using shared
decoding shots. By examining individual BP trajectories, we
investigate how calibration mitigates bit oscillations, promotes
convergence, and reduces reliance on OSD post-processing.

\noindent\textbf{End-to-end decoding efficiency.}
We optimize single-shot GNN inference and evaluate end-to-end
decoding latency, including the generation and delivery of
calibrated priors. We further examine the latency benefits
across code sizes and physical error rates, accounting for
both neural inference overhead and CPU decoding savings.

\noindent\textbf{Decoding under real-time constraints.}
We extend the calibration framework to Relay-BP and Tesseract. We demonstrate that calibrated priors
substantially reduce computational work and increase the
fraction of shots decoded correctly within short deadlines,
highlighting their potential for real-time QEC decoding.

\section{Background}
\label{sec:background}

\subsection{Quantum LDPC Codes}
\label{subsec:background_qldpc}

A stabilizer code encodes logical qubits in the simultaneous $+1$
eigenspace of its commuting Pauli checks.  A Calderbank--Shor--Steane
(CSS) code separates its $X$-type and $Z$-type checks into binary
checker matrices $H_X$ and $H_Z$, which
satisfy~\cite{calderbank1996good,steane1996error}
\[
 H_X H_Z^{\mathsf T}=0\bmod 2.
\]
For $[[n,k,d]]$ codes, $n$ denotes the number of physical qubits, $k$
the logical qubits, and $d$ the distance, i.e., the minimum weight of
a nontrivial logical operator. In a qLDPC family, check weight and the
number of checks incident on each qubit remain bounded as $n$
grows. This sparsity supports repeated syndrome extraction and
iterative decoding~\cite{mackay2004sparse}.

In BB72, BB144, and BB288, each stabilizer check acts on six data
qubits, three in each of two
blocks. 

\subsection{Circuit-Level Noise and Error Priors}
\label{subsec:background_noise_priors}

We devised a DEM simulator for syndrome extraction circuits using
Qiskit~\cite{javadiabhari2024qiskit}, with a circuit-level stochastic
Pauli noise model following the conventions of
Stim~\cite{gidney2021stim}.  At physical error rate $p$, preparation
and reset faults flip the prepared eigenstate with probability $p$,
while ancilla and terminal data qubit measurements experience outcome
flips with probability $p$.  At each idle location of a data qubit in
the syndrome extraction schedule, depolarizing noise assigns
probability $p/3$ to each of $X$, $Y$, and $Z$ operations as
introduced error. CNOT gates are subject to depolarizing noise,
assigning probability $p/15$ to each of the 15 nonidentity Pauli
operators in $\{I,X,Y,Z\}^{2}\setminus\{II\}$.  Faults at distinct
circuit locations are independent, whereas Pauli branches within each
depolarizing channel are mutually exclusive.  Preparation, reset, and
CNOT faults are applied after the corresponding operations, while
measurement faults occur immediately before readout.

For a given circuit and $p$, the DEM specifies the probability $p_i$
of each of its $N$ error mechanisms and the corresponding detector and
logical observable flips~\cite{derks2025designing}.  These
probabilities remain fixed across shots and constitute the
\emph{original priors}. Under the independent error mechanism
representation of the DEM, the simulator samples binary fault
indicators $e_i$ independently with $\Pr(e_i=1)=p_i$.  The sampled
error vector $\boldsymbol e$ determines the detector record
$\boldsymbol d=H\boldsymbol e$ and logical flips
$\boldsymbol o=O\boldsymbol e$, with all operations over
$\mathbb{F}_2$.  Column $i$ of the circuit-level matrices $H$ and $O$
identifies the detectors and logical observables flipped by error
mechanism $i$, respectively. The decoder observes $\boldsymbol d$ and
extrapolates possible error estimates via the priors.

\subsection{Belief-Propagation Decoding}
\label{subsec:background_bp_decoding}

BP exchanges messages on the Tanner graph of $H$, where variable
nodes represent error mechanisms and check nodes represent detectors,
to find an error estimate $\hat{\boldsymbol e}$ satisfying
$H\hat{\boldsymbol e}=\boldsymbol d$ over
$\mathbb{F}_2$~\cite{gallager1962low,poulin2008iterative}.
The initial log-likelihood ratio (LLR) for error mechanism $i$ is
\begin{equation}
    L_i^{(0)}=\log\frac{1-p_i}{p_i},
    \label{eq:bp-channel-llr}
\end{equation}
where calibrated BP replaces the original DEM prior $p_i$ with
$\widehat p_i(\boldsymbol d)$. At each iteration, variable nodes
combine their fixed input LLRs with incoming check messages.
The hard decision is $\hat e_i=1$ if the posterior LLR is
nonpositive and $\hat e_i=0$ otherwise.

Short cycles in the Tanner graph introduce correlations among BP
messages, while quantum degeneracy allows distinct error patterns
to produce the same syndrome and logical
effect~\cite{poulin2008iterative,roffe2020decoding}.
These properties can hinder BP convergence, which may manifest as
bit oscillations, where hard decisions repeatedly switch
between 0 and 1 while syndrome constraints remain
unsatisfied~\cite{wang2026parallelized}.
Section~\ref{subsec:bp-oscillation} examines how calibration of priors
mitigates such oscillations and promotes BP convergence.
When BP fails to converge, BP-OSD uses the final BP reliabilities
and Gaussian elimination to construct syndrome-consistent
corrections. We employ an order-10 combination-sweep
OSD~\cite{fossorier1995soft,roffe2020decoding}.

For all three BB codes, we use parallel min-sum BP with
iteration-dependent scaling $\alpha_t=1-2^{-t}$ for check-to-variable
messages, where $t\geq 1$ denotes the BP iteration index. BP
terminates upon syndrome satisfaction or after $1{,}000$ iterations,
whichever comes first. 

\section{Methodologies}
\label{sec:spacetime}

\IfFileExists{figures/spacetime.pdf}{%
\begin{figure*}[t]
 \centering
 \includegraphics[width=\linewidth]{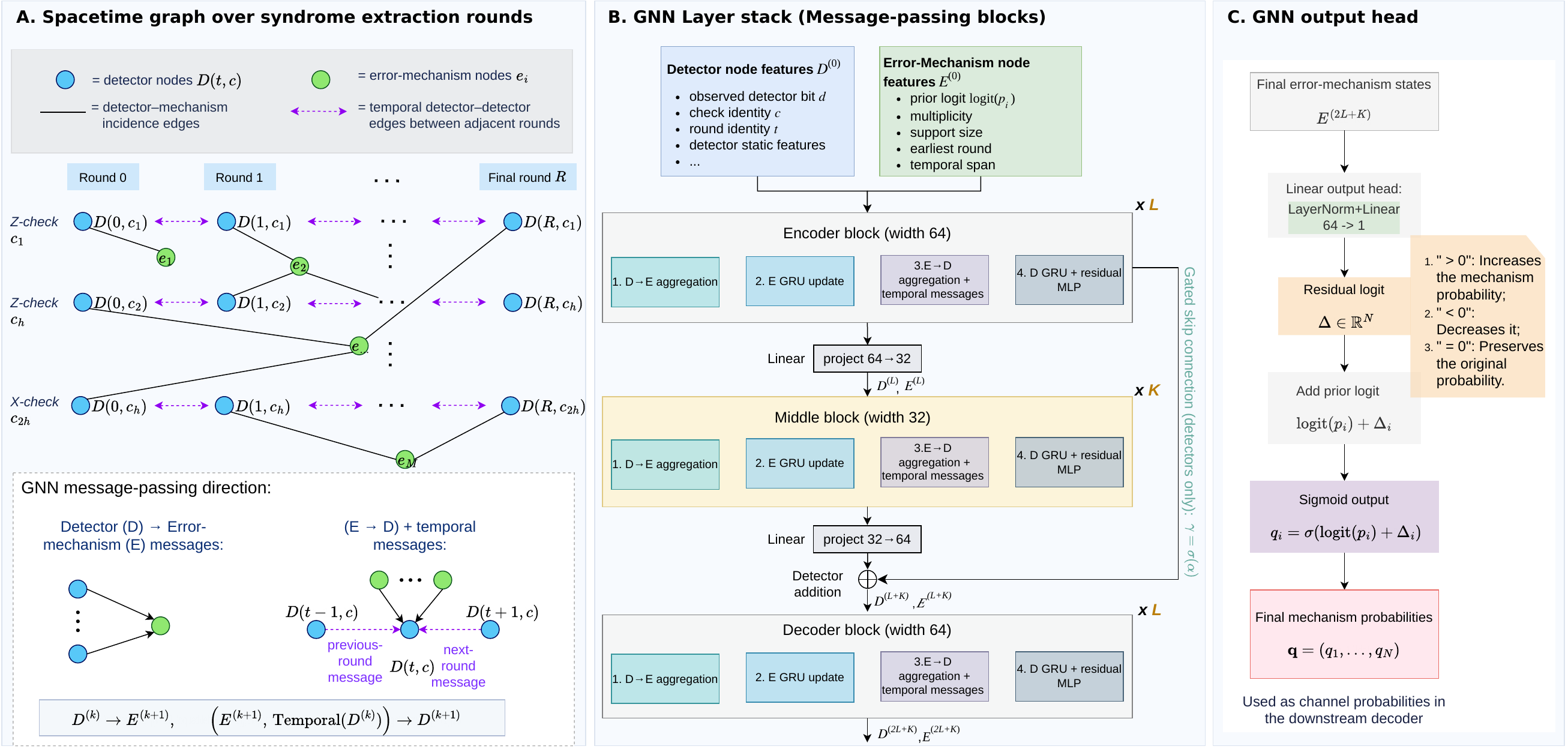}
    \caption{Spacetime QEC circuit encoding and model architecture.
    The graph connects error mechanisms to detectors across $R$
    syndrome extraction rounds, with bidirectional temporal edges.
    Although the spacetime graph can contain cycles, the GNN
    computation is feed-forward over message-passing blocks rather
    than syndrome extraction rounds.} The blocks span the encoder,
    middle stage, and decoder, sequentially updating both
    node types over the entire graph before producing residual
    logits to calibrate the original DEM priors.

\label{fig:spacetime-gnn}
\end{figure*}}

\subsection{Representation and Network}
\label{subsec:gnn-architecture}

\noindent\textbf{Spacetime syndrome-extraction graph.}
For a circuit with $R$ syndrome-extraction rounds, we represent
detectors as nodes $D(t,c)$, where $t=0,\ldots,R$ indexes the
detector time slice and $c$ indexes the stabilizer check.
Let $h$ denote the number of measured checks per check type
in each round, with $c=1,\ldots,h$ for $Z$-checks and
$c=h+1,\ldots,2h$ for $X$-checks.
Let $\mathbf{s}_t^b$ denote the check measurement outcomes
of type $b\in\{X,Z\}$ in syndrome-extraction round $t$,
$\mathbf{m}_{\mathrm{data}}$ the final data-qubit readout,
and $H_b\in\{H_X,H_Z\}$ the corresponding code-level
parity-check matrix.
For the check type matching the memory basis, the detector
map is defined as
\begin{equation}
\begin{aligned}
D_b(\mathbf{r})=\bigl[
    &\mathbf{s}_0^b,\,
    \mathbf{s}_1^b\oplus\mathbf{s}_0^b,\ldots,\\
    &\mathbf{s}_{R-1}^b\oplus\mathbf{s}_{R-2}^b,\,
    \mathbf{m}_{\mathrm{data}}H_b^T
    \oplus\mathbf{s}_{R-1}^b
\bigr],
\end{aligned}
\label{eq:detector-map}
\end{equation}
where $\mathbf{r}$ denotes the complete measurement record
for operations over $\mathbb{F}_2$.
The initial detectors ($t=0$) capture deviations from the
expected initial check outcomes, assumed to be zero;
the interior detectors ($1\leq t<R$) capture changes between
consecutive check measurements; and the terminal detectors
($t=R$) compare the last check measurements with the check
parities inferred from the final data-qubit readout.

As illustrated in Fig.~\ref{fig:spacetime-gnn}, each green column $i$
of the circuit-level DEM matrix $H$ defines an error-mechanism
node $e_i$, connected to every detector it flips.
Unlike the parity check matrices $H_X$ and $H_Z$ of the code,
$H$ describes the circuit-level relationships between detectors
and error mechanisms. Temporal edges connect $D(t,c)$ and $D(t+1,c)$
for the same check across successive detector time slices,
enabling the GNN to capture both detector--mechanism dependencies
and temporal correlations.

\textbf{Detector and error mechanism features.}
For detector $D(t,c)$, separate embeddings encode the observed bit
$d_{t,c}$ from $\boldsymbol d$, the check identity $c$, and the time
index $t$. Two indicators mark the initial ($t=0$) and terminal
($t=R$) boundaries.

Let $\mathcal{N}_M(t,c)$ denote the error mechanisms incident
to $D(t,c)$. The incidence degree and the sum of incident priors are replaced
\[
k_{t,c}=|\mathcal{N}_M(t,c)|,
\qquad
\rho_{t,c}=\sum_{i\in\mathcal{N}_M(t,c)}p_i.
\]
We use $\log(1+k_{t,c})$ and $\rho_{t,c}$, standardized
separately across detector nodes. For check coordinates
$(u_c,v_c)$ with periods $L_u$ and $L_v$, the four spatial
features are
$\sin(2\pi u_c/L_u)$, $\cos(2\pi u_c/L_u)$,
$\sin(2\pi v_c/L_v)$, and $\cos(2\pi v_c/L_v)$.

Together, these eight features form
$\boldsymbol{s}_{t,c}\in\mathbb{R}^{8}$.

We add a linear projection of these features to the three embeddings
and apply layer normalization to obtain
\[
\begin{aligned}
\boldsymbol{h}_{t,c}^{(0)}
=\operatorname{LN}_D\!\bigl(
&E_{\mathrm{bit}}(d_{t,c})
+E_{\mathrm{check}}(c)
+E_{\mathrm{time}}(t)\\
&+W_D\boldsymbol{s}_{t,c}+\boldsymbol{b}_D
\bigr),
\end{aligned}
\]
where each embedding is 64-dimensional and
$W_D\in\mathbb{R}^{64\times8}$.

For error mechanism $i$, let $\mu_i$ count the elementary faults grouped
into its node and let $\mathcal{N}_D(i)$ contain the detectors it flips.
Define its detector-support size
$s_i=|\mathcal{N}_D(i)|$, its earliest affected detector time
$t_i^{\min}$, and its temporal span
$\Delta t_i=t_i^{\max}-t_i^{\min}$, where the minimum and maximum
are taken over $\mathcal{N}_D(i)$. The feature vector is
\[
\boldsymbol{f}_i
=
\left[
\log\frac{p_i}{1-p_i},\;
\log(1+\mu_i),\;
s_i,\;
t_i^{\min},\;
\Delta t_i
\right]^{\mathsf T}.
\]
Each feature column is standardized across error mechanism
nodes, yielding $\widetilde{\boldsymbol{f}}_i$. A learned linear
projection followed by layer normalization initializes the node state as
\[
\boldsymbol{g}_i^{(0)}
=
\operatorname{LN}_M\!\left(
W_M\widetilde{\boldsymbol{f}}_i+\boldsymbol{b}_M
\right)
\in\mathbb{R}^{64}.
\]

\textbf{GNN message-passing block.}
We adopt a symmetric $L$--$k$--$L$ architecture, in which the
encoder and decoder each contain $L$ message-passing blocks
and the middle stage contains $k$ blocks, giving a total
of $2L+k$ blocks.
%
%
Drawing on sequential updates in bipartite GNNs~\cite{gasse2019exact}
and serial BP schedules~\cite{vilacasado2007informed,
sharon2007efficient,maan2026decoding}, we update the two node
types sequentially within each block. Each error mechanism
node first averages projected messages from its incident
detectors and updates its state using a gated recurrent
unit (GRU). Each detector node then aggregates messages
from the updated error mechanism nodes and temporally
adjacent detectors, followed by a GRU and a residual
multilayer perceptron. Nodes of the same type are updated
in parallel. This update order allows syndrome information
to propagate between detectors through a shared error
mechanism within a single block.

For the three-code comparison, we adopt a 30-block architecture
with $L=8$ and $k=14$, corresponding to the $8$--$14$--$8$ layout.
Using this architecture on BB144 at $p=0.005$, sequential
updates reduce the estimated LER per round by $16.2\%$ for BP
and $7.6\%$ for BP-OSD compared with synchronous updates,
while reducing mean end-to-end latency by $3.9\%$ and $6.1\%$,
respectively. 

Separate linear projections for
detector and error mechanism nodes reduce the feature width from 64 in
the encoder to 32 in the middle stage. Like a $1\times1$ convolution
used to reduce channel width~\cite{he2016deep}, each projection mixes
features within a node and shares its weights across all nodes of that
type. A second pair of projections restores the width to 64 for the
decoder. Before the decoder blocks, a learned
scalar gate adds a fraction of the final encoder state to the
projected state of each detector. This skip connection applies only to
detector nodes, preserving
their earlier representations and facilitating information
flow across the middle blocks.

\textbf{Final prediction.}
For each error mechanism $i$, the readout layer normalizes its final
state $\boldsymbol g_i^{(30)}$ and maps its 64 features to a scalar
residual $\Delta_i$. With $\sigma$ denoting the sigmoid, the calibrated
probability is
\begin{equation}
 q_i=\sigma\!\left(\log\frac{p_i}{1-p_i}+\Delta_i\right).
 \label{eq:calibrated-prior}
\end{equation}
A positive residual increases the fault probability and a zero residual
preserves the original prior. We clip $q_i$ to $[10^{-9},1-10^{-9}]$
before using it in place of $p_i$ in Eq.~\eqref{eq:bp-channel-llr}.

\subsection{Training}
\label{subsec:training-objective}

We train one network per code on its spacetime syndrome-extraction
graph at $p_{\mathrm{train}}=0.006$. Given the detector record
$\mathbf d^{(s)}$ of shot $s$, the original DEM vector of priors
$\mathbf p$, and the spacetime graph structure represented by $H$,
the GNN predicts a calibrated prior for each error mechanism:
\begin{equation}
    q_i^{(s)}
    = \widehat p_i(\mathbf d^{(s)})
    = f_\theta(\mathbf d^{(s)},\mathbf p,H)_i,
    \label{eq:prior-calibration-mapping}
\end{equation}
where $f_\theta$ denotes the GNN parameterized by trainable weights
$\theta$, and $q_i^{(s)}$ is the calibrated probability at error
mechanism node $i$ (Eq.~\eqref{eq:calibrated-prior}).

During training, we use the sampled fault indicator $e_i^{(s)}$
as the supervision target for $q_i^{(s)}$. We minimize the mean
binary cross-entropy (BCE) over the shots in minibatch $\mathcal B$
and the $N$ error mechanism nodes:
\begin{equation}
    \begin{aligned}
    \mathcal L_{\mathrm{BCE}}(\theta)
    &= \frac{1}{|\mathcal B|N}
    \sum_{s\in\mathcal B}\sum_{i=1}^{N}
    \ell_{\mathrm{BCE}}(e_i^{(s)},q_i^{(s)}),\\
    \ell_{\mathrm{BCE}}(e,q)
    &= -e\log q-(1-e)\log(1-q).
    \end{aligned}
    \label{eq:prior-training-loss}
\end{equation}
The loss is computed directly from the predicted logits for
numerical stability. At inference, the network weights are frozen,
and calibrated priors are generated using only the observed detector
record, original DEM priors, and graph structure, without requiring
ground-truth fault indicators.

\section{Single-Shot Inference Optimization}
\label{sec:inference-optimization}

Since BP requires the complete vector of probabilities (one for each
prior) before its first iteration, we optimize single-shot inference
from receiving a detector record on the CPU to delivering the
calibrated priors to the CPU decoder.

\noindent\textbf{Static graph and feature caching.}
For a given code and physical error rate, the spacetime graph
connectivity and initial error-mechanism features remain fixed
across shots, although individual fault realizations vary randomly
from shot to shot. We therefore precompute the initial state of each
error-mechanism node and the two possible initial states of each
detector node. During inference, each detector bit directly selects
its corresponding state. To reduce memory traffic, we store
neighbor indices in 16-bit integers and retain only one aggregation
weight per row, since all nonzero entries within each row share
the same weight.

\noindent\textbf{GPU message-passing optimization.}
We use fused 
Triton~\cite{tillet2019triton}
kernels
to reduce kernel launches and intermediate memory
accesses.
%
%
In the detector-to-mechanism
direction, a fused kernel gathers projected detector messages
and updates the GRU states of error-mechanism nodes.
In the reverse direction, messages from incident error-mechanism
nodes and temporally adjacent detectors are combined directly
within the detector projection, eliminating the need to
materialize their concatenation. We use FP16 operands for GRU
matrix products at the precision used during training (the effect
of coarser formats such as FP8 on calibrated priors and LER remains untested) and FP32 accumulation for neighborhood aggregation.
Since the output head depends only on error-mechanism states,
the detector update in the final message-passing block is omitted.

\noindent\textbf{Output generation and decoder handoff.}
The GPU computes the calibrated probabilities using
Eq.~\eqref{eq:calibrated-prior}, applies the decoder's probability
bounds, and writes the resulting FP64 priors in the column order of
the DEM matrix $H$ required by the CPU decoder. We capture the
inference operations and host--device data transfers in a CUDA Graph
using reusable pinned host buffers. Each shot therefore requires only
one CUDA Graph replay and one synchronization before the calibrated
priors become available to the CPU decoder.

Table~\ref{tab:prior-generation-cost} compares the optimized
implementation with the FP32 PyTorch reference (about 35\,ms/shot
for each of the three codes) using the same trained checkpoint at $p=0.006$.
From BB72 to BB288, optimized latency rises from 0.705 to
2.939\,ms/shot and the speedup falls from $50.5\times$ to $12.1\times$,
consistent with processing a larger spacetime graph ($2{,}484$ to $28{,}944$
nodes and $7{,}776$ to $91{,}584$ detector--mechanism edges) and delivering
more priors per shot ($2{,}232$ to $26{,}208$) even after kernel fusion and CUDA Graph replay
reduce launch overhead.

\begin{table}[h]
 \caption{Mean time for generation of priors and CPU handoff at $p=0.006$.
 Speedup is the ratio of reference to optimized mean time for this stage.}
 \label{tab:prior-generation-cost}
 \centering
 \begin{tabular}{@{}lrr@{}}
 \toprule
 Code & Optimized time (ms/shot) & Speedup \\
 \midrule
 $[[72,12,6]]$   & 0.705 & $50.5\times$ \\
 $[[144,12,12]]$ & 1.280 & $27.0\times$ \\
 $[[288,12,18]]$ & 2.939 & $12.1\times$ \\
 \bottomrule
 \end{tabular}
\end{table}

\section{Simulation Results}
\label{sec:simulation-results}

We evaluate original and calibrated priors in $Z$-basis memory
experiments on BB72, BB144, and BB288, using $R=d$
syndrome-extraction rounds (6, 12, and 18, respectively).
The decoder uses detector outcomes associated with the $n/2$
$Z$-checks to predict flips of the $k$ logical $Z$ readouts.
We evaluate the optimized calibrator
(Section~\ref{sec:inference-optimization}) at seven physical
error rates from $0.001$ to $0.007$ in increments of $0.001$,
including the training rate of $0.006$.
For each code--rate setting, all decoders use shared shots
and the BP settings in Section~\ref{subsec:background_bp_decoding}.

\begin{figure*}[ht]
 \centering
 \includegraphics[width=\linewidth,height=0.7\textheight,keepaspectratio]{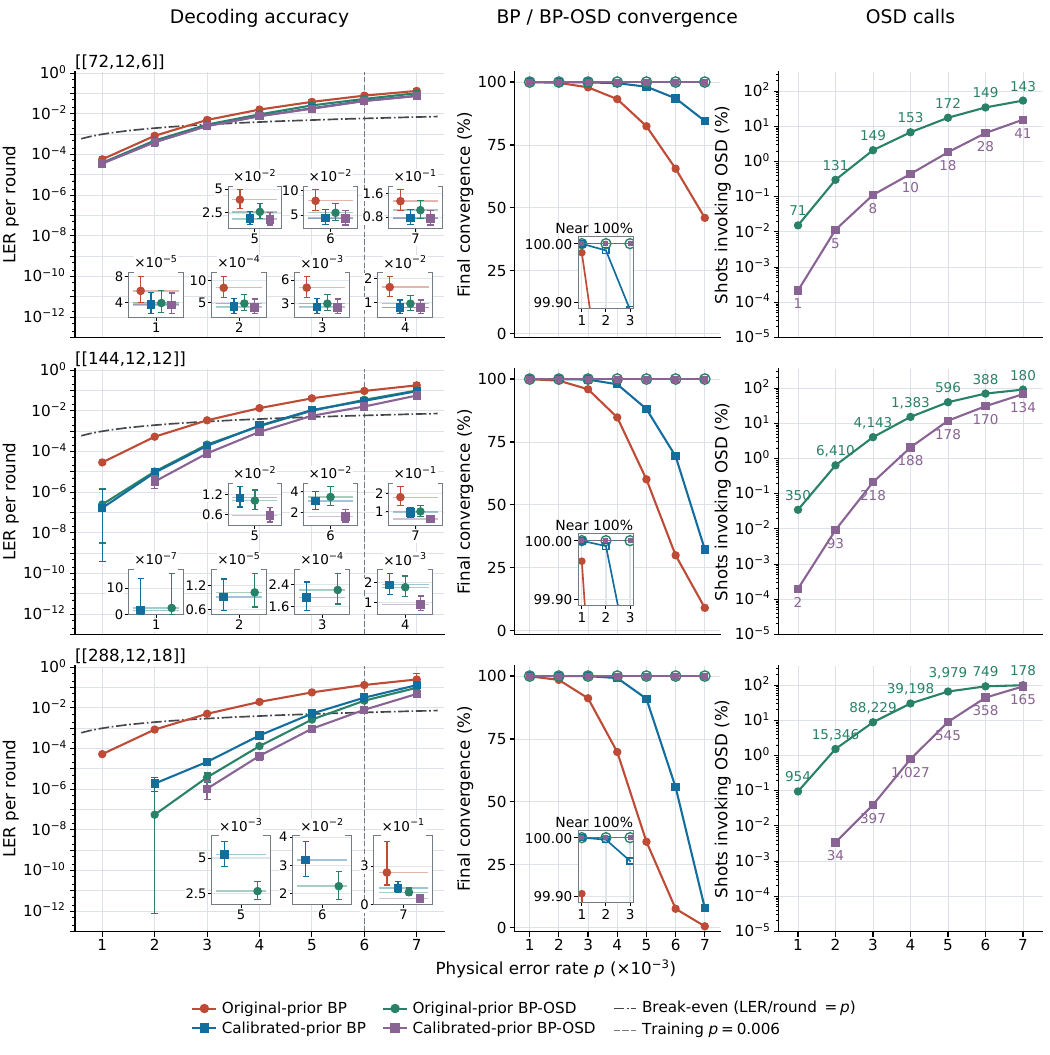}
 \caption{Decoding accuracy with original and calibrated priors. Rows
   show the $[[72,12,6]]$, $[[144,12,12]]$, and $[[288,12,18]]$ codes
   from top to bottom. Left panels: LER per round. Middle panels: final
   convergence rate for each decoder, with insets near 100\%. Right
   panels: percentage of shots invoking OSD, with call counts
   at the markers.  At a tested rate with zero recorded failures
   (left) or zero OSD calls (right), the logarithmic panel omits that
   decoder's marker and its adjoining line segments.}
 \Description{At each tested rate, calibrated BP converges on more
 shots than original-prior BP. Both BP-OSD variants reach full final
 convergence. Calibrated priors reduce the frequency of fallback and
 generally lower logical error.}
 \label{fig:calibrated-prior-accuracy}
\end{figure*}

\subsection{Metrics}
\label{subsec:evaluation-metrics}

\noindent\textbf{Logical error rate.}
A decoding shot is successful if the final correction
$\hat{\boldsymbol e}$ satisfies both the syndrome constraints
($H\hat{\boldsymbol e}=\boldsymbol d$) and the logical
constraints ($O\hat{\boldsymbol e}=\boldsymbol o$).
Each unsuccessful shot is counted as one logical failure.
Given $F$ failures over $N_{\mathrm{s}}$ shots with $R$
syndrome-extraction rounds per shot, the estimated LER per shot
and its per-round equivalent are
\begin{equation}
 \widehat L_{\mathrm{shot}}=\frac{F}{N_{\mathrm{s}}},\qquad
 \widehat L_{\mathrm{round}}=1-(1-\widehat L_{\mathrm{shot}})^{1/R}.
 \label{eq:simulation-ler}
\end{equation}
The latter represents the constant per-round failure probability
that reproduces the observed survival probability over $R$ rounds.
All subsequent LER comparisons use this per-round scale.
The relative LER reduction is
\[
 100\left(1-\frac{\widehat L_{\mathrm{round,cal}}}
 {\widehat L_{\mathrm{round,orig}}}\right).
\]
We report the arithmetic mean of these reductions, assigning
equal weight to each code--rate setting with a nonzero
original-prior LER estimate.
The dash-dotted line indicates the break-even condition
($\widehat L_{\mathrm{round}}=p$).

For each code--rate setting, shared-shot evaluation continues
until every BP-OSD variant records at least 100 logical failures
or the sample reaches one million shots.
We compute 95\% time-uniform confidence sequences
for the shot failure probabilities using a Jeffreys
beta mixture~\cite{jeffreys1946invariant,howard2021time}.
%
%
%
The confidence bounds are transformed to the per-round scale
using Eq.~\eqref{eq:simulation-ler}.

\noindent\textbf{Convergence and OSD invocation.}
Final convergence is the percentage of shots whose returned
corrections satisfy the syndrome constraints, regardless of
logical correctness. The OSD invocation rate is the percentage
of shots requiring OSD because BP fails to converge within
the iteration budget.

\noindent\textbf{Latency and speedup.}
Let $C_s$ denote the CPU decoding time for shot $s$ and $G_s$
the time required for the generation of priors and delivery.
The end-to-end decoding latency is $T_s=C_s+G_s$, with
$G_s=0$ for original-prior decoding.
We define speedup as
$\overline T_{\mathrm{orig}}/\overline T_{\mathrm{cal}}$
for the same decoder, code, and physical error rate.
Overall speedup is summarized by the equally weighted
geometric mean across the 21 code--rate settings.

For calibrated decoding, the per-shot neural-time share is
$100G_s/T_s$, while the aggregate neural-time share is
$100\overline{G}/\overline{T}$, which weights shots by their
total decoding duration.

Latency measurements use the first $50{,}000$ shots of the same
stream used for accuracy evaluation at each code and PER,
regardless of the accuracy stopping criterion. All latency
experiments are conducted using an AMD EPYC 8124P CPU and
an NVIDIA GeForce RTX 4060 Ti GPU.

\subsection{Logical Accuracy, Convergence, and OSD Calls}

\noindent\textbf{Accuracy gains across physical error rates.}
Figure~\ref{fig:calibrated-prior-accuracy} compares the four decoders.
Calibration reduces the BP LER per round in all 21 code--rate
settings and the BP-OSD LER in 20 settings. In the remaining
setting, BB288 at $p=0.001$, both BP-OSD variants record zero
logical failures over one million shots.
At the training rate of $p=0.006$, calibration reduces the BP LER
by $44.1\%$, $67.4\%$, and $76.2\%$ for BB72, BB144, and BB288,
respectively, with corresponding BP-OSD reductions of $21.7\%$,
$53.1\%$, and $64.4\%$.
Among the tested rates, calibrated BP-OSD remains below
break-even through $p=0.003$ for BB72, $0.004$ for BB144,
and $0.005$ for BB288.

\noindent\textbf{Improved BP convergence and reduced OSD reliance.}
Calibration improves BP convergence and consequently reduces
the frequency of OSD invocation. At $p=0.006$, the OSD call
rate decreases from $34.4\%$ to $6.5\%$ for BB72, from
$70.0\%$ to $30.7\%$ for BB144, and from $92.5\%$ to $44.2\%$
for BB288.
Both BP-OSD variants achieve syndrome satisfaction on every
sampled shot; their remaining LER differences therefore reflect
differences in logical decoding accuracy. For BB288 at
$p=0.007$, for example, both variants invoke OSD on more than
$90\%$ of shots, yet calibration reduces the LER per round
from $0.0979$ to $0.0486$.

For BB72, the calibrated BP and BP-OSD LER curves nearly coincide.
Across the seven test rates, OSD reduces the LER per round by
$22.9\%$--$42.0\%$ with original priors but by less than $5\%$
with calibrated priors.
At $p=0.004$, both calibrated decoders record 103 failures
on the same $2{,}255$ shots, despite 10 OSD calls.
At $p=0.006$, OSD successfully recovers only 3 of the 28
shots on which calibrated BP reaches the iteration limit,
while increasing mean end-to-end latency from $5.81$ to
$7.44$\,ms/shot ($28\%$).
Calibrated BP thus retains nearly all the observed decoding
accuracy of calibrated BP-OSD for BB72 while avoiding OSD's
Gaussian elimination, whose worst-case complexity is cubic
in the dimension of the linear system~\cite{hillmann2025localized}.

\begin{figure*}[t]
 \centering
 \includegraphics[width=\linewidth,height=0.7\textheight,keepaspectratio]{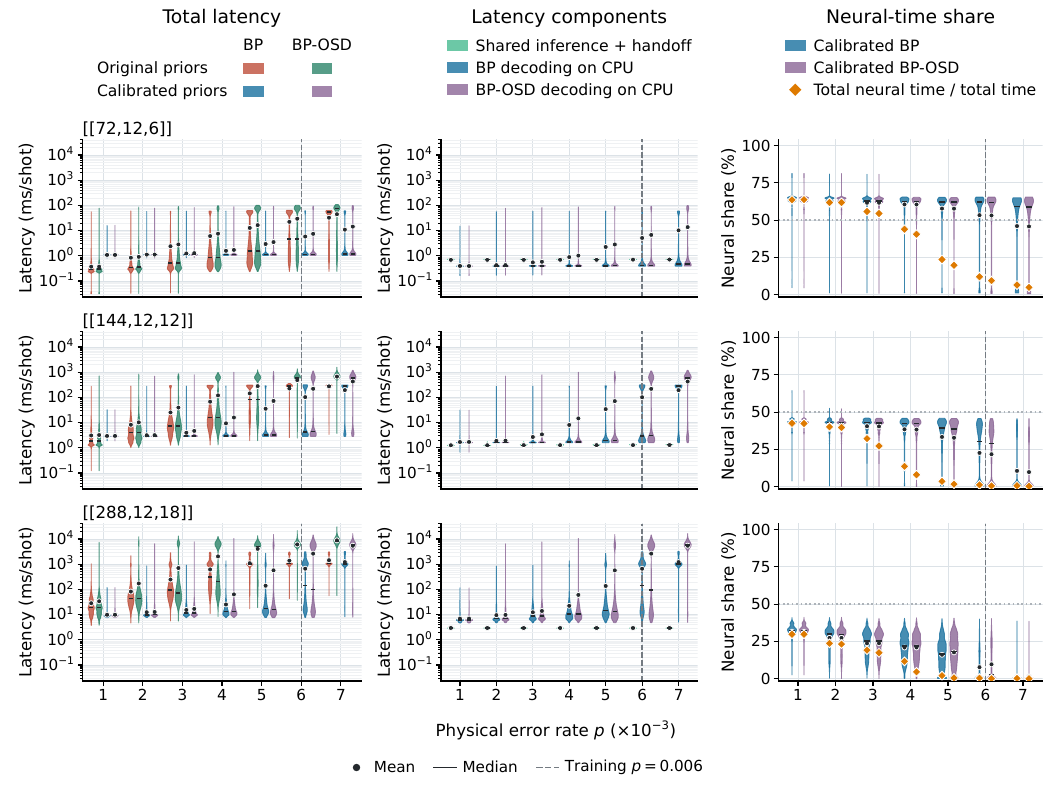}
 \caption{Per-shot decoding latency for the $[[72,12,6]]$, $[[144,12,12]]$,
 and $[[288,12,18]]$ codes (top to bottom). Left panels: total
 time for the four decoders. Middle panels: shared
 inference and handoff time vs. CPU
 decoding time for each calibrated decoder. Right panels:
 neural fraction of each shot's total time. Dots and horizontal marks
 indicate means and medians. Diamonds give summed neural time divided
 by summed total time.}
 \Description{The total-time violins show a low-noise slowdown on the
 [[72,12,6]] code and large mean speedups at intermediate noise on the
 [[288,12,18]] code. The neural
 component varies little with noise within each code. Long CPU decodes
 reduce the neural share of total elapsed decoding time.}
 \label{fig:calibrated-prior-latency}
\end{figure*}

\noindent\textbf{Calibrated BP vs. original-prior BP-OSD.}
As shown in Figs.~\ref{fig:calibrated-prior-accuracy}
and~\ref{fig:calibrated-prior-latency}, calibrated BP alone
achieves both lower LER and lower mean end-to-end latency
than original-prior BP-OSD at five of seven test rates
for both BB72 and BB144.
At $p=0.006$, calibrated BP reduces the LER per round from
$0.0547$ to $0.0443$ and mean latency from $29.65$ to
$5.81$\,ms/shot for BB72. For BB144, the corresponding
reductions are from $0.0351$ to $0.0311$ and from $485.30$
to $102.44$\,ms/shot.
For BB288, calibrated BP is faster but yields a higher LER
($0.0319$ versus $0.0227$), whereas calibrated BP-OSD
further reduces the LER to $0.00808$.

To further examine the accuracy gains, we consider shots at
$p=0.006$ on which calibrated BP converges while original-prior
BP requires OSD. Although both decoders satisfy the same
syndrome, their logical failure counts differ substantially.
On BB72, calibrated BP and original-prior BP-OSD record
54 and 78 failures, respectively, among 121 such shots.
The corresponding counts are 5 versus 56 among 223 BB144
shots and 0 versus 66 among 391 BB288 shots.
These results show that, on this subset, calibrated BP
not only avoids OSD but also more frequently recovers the
correct logical readout. 

\begin{figure}[ht]
 \centering
 \includegraphics[width=0.86\linewidth,height=0.45\textheight,keepaspectratio]{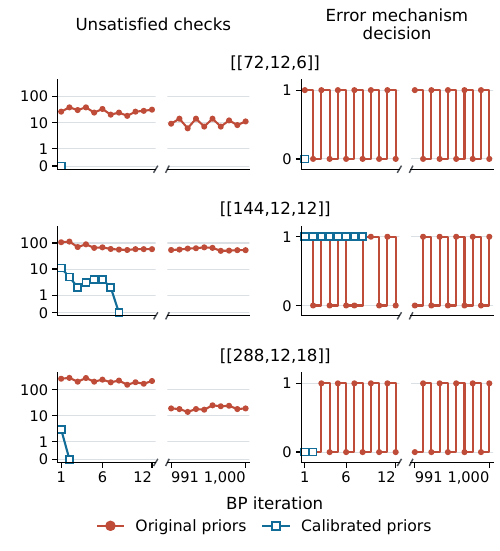}
 \caption{Paired BP traces at $p=0.006$ for the $[[72,12,6]]$,
 $[[144,12,12]]$, and $[[288,12,18]]$ codes (top to bottom).
 For each code, we show the first test shot on which original-prior BP
 reached the cap with at least one hard decision alternating throughout
 the final ten iterations and calibrated BP decoded correctly.
 The left panels count unsatisfied detector checks. The right panels
 track the lowest-index error mechanism with this alternating pattern.
 A value of 1 means that BP includes it in the correction. The windows
 show iterations 1--12 and 991--1,000. Each trace ends when BP stops.}
 \Description{Three paired traces compare original and calibrated BP.
 Original-prior BP still alternates on the displayed error mechanism in the final
 ten iterations of each example. Calibrated BP reaches zero
 unsatisfied checks after one, eight, and two iterations.}
 \label{fig:bp-oscillation}
\end{figure}

\subsection{How Calibration Changes Oscillatory BP Decisions}
\label{subsec:bp-oscillation}

Across all three codes, calibrated BP satisfies the syndrome on
more shots within the same iteration budget. This raises the
question of why changing only the priors can accelerate BP
convergence on the same detector record.
%
Our observations suggest that repeated oscillations in the hard
decisions of individual error mechanisms across successive
iterations are one of the causes of BP nonconvergence.

We define a hard-decision reversal as a sequence of $0,1,0$ or
$1,0,1$ for an error mechanism over three consecutive iterations.
At $p=0.006$, we count reversals through iteration 32 or until
BP converges, whichever occurs first. Calibrated BP exhibits
fewer reversals than original-prior BP on all 192 examined
shots (64 per code). To account for differences in convergence
time, we also compare the first eight iterations on the 87
shots for which both decoders run for at least eight iterations.
Calibrated BP exhibits fewer reversals on every such shot.

We further examine persistent bit oscillations by identifying
shots in which the hard decision of at least one error mechanism
alternates at every update between iterations 991 and 1,000.
With calibrated priors, the number of such shots decreases
from 7 to 0 for BB72, from 22 to 4 for BB144, and from 33 to 4
for BB288. Figure~\ref{fig:bp-oscillation} illustrates one
original-prior BP trajectory per code. In these examples, 18,
2, and 1 error mechanisms, respectively, exhibit persistent
oscillations, leaving 11, 53, and 19 unsatisfied checks at the
iteration limit. With calibrated priors, BP recovers the correct
logical readout in 1, 8, and 2 iterations, respectively.
For BB72, the calibrated priors already yield a syndrome-consistent
correction before the first update. For BB144, calibration
increases the prior of the displayed error mechanism from
0.008 to 0.808, and BP includes it in the correction throughout
all eight iterations.

\subsection{Decoding Latency and Neural-Time Share}

\noindent\textbf{End-to-end decoding latency.}
BP with calibrated priors achieves lower mean end-to-end
latency than BP with original priors at all seven test rates
on BB144 and BB288 (Fig.~\ref{fig:calibrated-prior-latency}).
At low PERs, larger codes exhibit greater end-to-end
speedups. Even at the lowest tested PER ($p=0.001$),
calibration achieves speedups of $1.04\times$ for BP and
$1.08\times$ for BP-OSD on BB144, increasing to $2.85\times$
and $3.41\times$, respectively, on BB288.
On BB72, however, inference and handoff overhead dominate
at low noise, with CPU time savings offsetting this overhead
from $p=0.003$ onward.
At $p=0.004$, the BP speedup increases with code size,
from $3.84\times$ for BB72 to $7.23\times$ for BB144 and
$24.46\times$ for BB288. At the training rate ($p=0.006$),
the BP speedups are $3.82\times$, $2.19\times$, and $2.09\times$,
respectively, with corresponding BP-OSD speedups of
$3.98\times$, $2.22\times$, and $2.31\times$.
Across all 21 code--rate settings, the calibration of priors
achieves geometric mean speedups of $3.10\times$ for BP
and $3.68\times$ for BP-OSD.
These results suggest that the calibration of priors is
particularly beneficial for larger codes at low PERs, where
CPU decoding savings can more readily offset neural inference
overhead.

\noindent\textbf{CPU decoding savings and calibration overhead.}
As shown in the latency components in Fig.~\ref{fig:calibrated-prior-latency}, 
calibration reduces mean CPU
decoding time in 20 of 21 code--rate settings for both BP
and BP-OSD, including the cost of installing the calibrated
priors. The only exception is BB72 at $p=0.001$, where mean
CPU time increases from $0.371$ to $0.395$\,ms/shot for BP
and from $0.372$ to $0.393$\,ms/shot for BP-OSD.
On BB72 at $p=0.002$, calibration saves $0.41$ and
$0.48$\,ms/shot in CPU decoding for BP and BP-OSD,
respectively, but incurs $0.69$\,ms/shot for the generation of priors
and delivery. Thus, CPU decoding savings do not necessarily
translate into end-to-end speedups at low physical error rates.

\noindent\textbf{Simultaneous accuracy and latency improvements.}
Calibration reduces both estimated LER and mean end-to-end
latency in 19 of 21 settings for BP and 18 of 21 for BP-OSD.
Calibrated BP-OSD is also faster on BB288 at $p=0.001$,
where both variants record zero logical failures.
On BB72 at $p=0.001$, original-prior BP-OSD invokes OSD
on only 71 of $462{,}494$ accuracy evaluation shots,
leaving limited room for CPU time savings.
Consequently, calibration increases mean latency from
$0.37$ to $1.08$\,ms/shot.
In contrast, on BB288 at $p=0.003$, calibration reduces
OSD calls from $88{,}229$ to 397 and logical failures
from 69 to 19 over one million shared accuracy evaluation
shots. The corresponding timing experiment shows a reduction
in mean BP-OSD latency from $703.37$ to $16.88$\,ms/shot,
yielding a $41.7\times$ speedup.
At $p=0.007$, where OSD invocation remains frequent with
both priors, the speedup decreases to $1.63\times$.

\noindent\textbf{Neural-time share.}
Mean inference and handoff time remains relatively stable
across physical error rates, at approximately $0.7$, $1.3$,
and $2.9$\,ms/shot for BB72, BB144, and BB288, respectively.
The increase in end-to-end latency with noise is therefore
primarily attributable to CPU decoding.
At the three lowest rates on BB72, inference and handoff
account for $54.4\%$--$63.7\%$ of summed end-to-end time.
At $p=0.007$, although the median per-shot neural-time share
is approximately $59\%$ for both decoders, the summed-time
share decreases to $6.5\%$ for BP and $4.9\%$ for BP-OSD.
A similar disparity appears on BB144 at $p=0.006$, where
calibrated BP-OSD has a median latency of $4.39$\,ms/shot
but a mean of $218.79$\,ms/shot.
The median per-shot neural-time share is $28.9\%$, whereas
the summed-time share is only $0.59\%$.
This disparity reflects the long-tailed CPU decoding latency
distributions, in which a small fraction of time-consuming
shots contributes disproportionately to the total decoding time.

\section{Decoding Under Time Constraints}
\label{sec:decoding-time-budget}

To investigate the applicability of our calibration framework
across decoder families, we extend the BB144 GNN to
Relay-BP~\cite{muller2025relay} and
Tesseract~\cite{beni2025tesseract} without retraining.
Although calibration does not necessarily improve decoding accuracy
when sufficient time is available, it substantially increases the
fraction of shots decoded correctly within short deadlines,
highlighting its potential for real-time decoding.

\noindent\textbf{Decoding settings.}
Relay-BP targets five convergences (Relay-BP-5) with fixed
scaling $\alpha=1$. The initial BP stage runs for up to
80 iterations with a memory strength of $0.125$, followed
by up to 600 relay legs, each capped at 60 iterations,
with memory strengths sampled from $[-0.24,0.66]$.
Tesseract uses its short-beam configuration with a detector
beam of 15, 16 detector orderings, and a priority queue
limit of $200{,}000$. 
Following the evaluation protocol in
Section~\ref{subsec:evaluation-metrics}, $50{,}000$ shots are used to measure latency
for all four Relay-BP and Tesseract configurations, with decoding
deadlines applied retrospectively to the measured end-to-end
latencies.

\noindent\textbf{Integration of calibrated priors.}
The GNN supplies the same calibrated error probabilities
$q_i^{(s)}$ to both decoders. Relay-BP directly computes
signed channel LLRs from these probabilities using
Eq.~\eqref{eq:bp-channel-llr} and decodes the original
syndrome $\boldsymbol d$. Tesseract also derives its search
costs from channel LLRs but requires nonnegative costs.
Since $q_i^{(s)}>1/2$ produces a negative LLR, the
corresponding fault variables are complemented for
Tesseract only.

Specifically, a binary flip mask
$b_i=\mathbf{1}\{q_i^{(s)}>1/2\}$ defines the transformed
fault variables $\tilde e_i=e_i\oplus b_i$, with probabilities
\[
  \tilde q_i=\min\{q_i^{(s)},1-q_i^{(s)}\}.
\]
This transformation ensures nonnegative LLRs for all
error mechanisms. Since the original fault vector satisfies
$H\boldsymbol e=\boldsymbol d$ over $\mathrm{GF}(2)$,
the transformed variables satisfy
$H\tilde{\boldsymbol e}=\boldsymbol d\oplus H\boldsymbol b$.
Tesseract therefore decodes the residual syndrome
$\tilde{\boldsymbol d}=\boldsymbol d\oplus H\boldsymbol b$
using the transformed probabilities $\tilde q_i$.

Given a transformed correction $\boldsymbol x$ returned by
Tesseract, the original correction is restored as
$\hat{\boldsymbol e}=\boldsymbol x\oplus\boldsymbol b$
before computing the logical readout. This change of
variables preserves the probability of each candidate
under the independent error mechanism model and its
consistency with the original syndrome
($H\hat{\boldsymbol e}=\boldsymbol d$).
Since all original DEM priors in our experiments are below
$1/2$, no transformation is required for the Tesseract
baseline.

\begin{figure}[t]
 \centering
 \includegraphics[width=\linewidth]{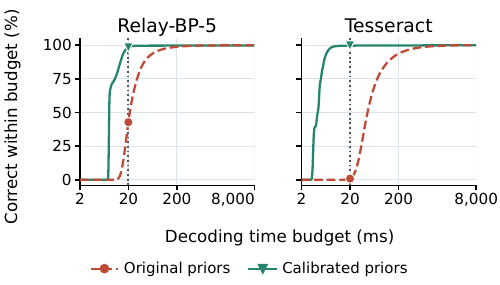}
 \caption{Percentage of all timed shots decoded correctly within
 each budget for the $[[144,12,12]]$ code at $p=0.003$. Dotted
 lines mark the example deadline. 
}
 \Description{For both decoders, the calibrated curve rises earlier
 and approaches 100 percent more quickly. The original curve
 overtakes it at a shorter deadline for Relay-BP than for Tesseract.}
 \label{fig:bb144-decoding-time-budget}
\end{figure}

\noindent\textbf{Decoding accuracy within a deadline.}
Although increasing the decoding time budget may reduce the
number of decoding failures, longer decoding latencies are less compatible
with the stringent latency requirements of real-time QEC decoding.
We therefore focus on decoding deadlines up to 20\,ms.
At this illustrative deadline (Fig.~\ref{fig:bb144-decoding-time-budget}), calibration
increases the fraction of shots decoded correctly in time
from $42.84\%$ to $98.29\%$ for Relay-BP and from
$0.96\%$ to $99.70\%$ for Tesseract.
Among the shots decoded correctly within the deadline
only with calibrated priors, $27{,}842$ of $27{,}846$
for Relay-BP and $49{,}369$ of $49{,}370$ for Tesseract
are also decoded correctly with the original priors,
but after the deadline. Conversely, 122 Relay-BP shots
are decoded correctly with both sets of priors but meet
the deadline only with the original priors. No Tesseract
shot exhibits this behavior.
These results demonstrate that the calibration of priors
substantially increases the fraction of correct responses
returned within the specified deadline, highlighting its
potential to meet the latency requirements of real-time
decoding.

\noindent\textbf{Reduction in computational work.}
To understand the observed speedups, we examine syndrome weights
across all timed shots and replay the first $1{,}024$ shots to
quantify the computational work of each decoder.
Across the timed shots, the median syndrome weight
decreases from 96 in $\boldsymbol d$ to 3 in
$\tilde{\boldsymbol d}$. The residual syndrome is zero
on $19{,}653$ shots, eliminating the need for Tesseract
to search for additional error mechanisms.
For Relay-BP, the residual weight quantifies the number
of unsatisfied checks implied by the initial hard decisions
derived from the calibrated LLRs, rather than a transformed
syndrome supplied to the decoder.
In the replay experiments, calibration reduces the median
Relay-BP iteration count from 79 to 5 and the median number
of Tesseract priority queue removals from $5{,}998$ to 48.
These reductions explain the substantial latency improvements
observed for both decoders.

\section{Conclusions}
We trained one spacetime GNN for each of BB72, BB144, and BB288 at
$p=0.006$ to calibrate the error mechanism priors from each shot's
detector record. Across seven test rates, calibration lowered the
estimated LER per round for BP in all 21 code--rate settings and for
BP-OSD in 20. In the remaining setting, both BP-OSD variants decoded
all one million shots correctly. On the 192 shots examined at
$p=0.006$, calibrated BP made fewer early hard-decision
reversals. Across the accuracy sweep, more shots converged during BP,
reducing the need for OSD.

Calibrated BP alone achieved both a lower LER and a lower mean
end-to-end latency than original-prior BP-OSD in 10 of the 21 settings.
Compared with original-prior BP, the time saved in CPU decoding
covered the cost of inference and handoff at every tested rate on
BB144 and BB288. On BB72, it first covered that cost at $p=0.003$. On BB144 at $p=0.003$, calibration reduced Relay-BP iterations
and Tesseract search effort, helping both decoders return more
correct results under short deadlines.

\bibliographystyle{ACM-Reference-Format}
\bibliography{refs}

\section*{AI Use Disclosure}
ChatGPT 5.5 was used to extend and run the simulation
code and to generate the plotting code for figures based on experimental
data.

\end{document}